# Robot Anthropomorphism and Human–Robot Collaborative Performance: A Meta-Analysis

DAN NI, School of Business, Sun Yat-sen University, China

PUCHU ZHAO, School of Management, Xiamen University, China

XUHUA WEI, School of Management, Lanzhou University, China

KAI CHI YAM, Department of Management and Organization, National University of Singapore, Singapore

DONG JU, Business School, Beijing Normal University, China

XIN QIN, School of Business, Sun Yat-sen University, China

**Abstract:** Anthropomorphism has emerged as one of the most consequential design principles in human–robot interactions (HRI). Given the widespread adoption of robots at work and in lives, scholars have focused on how anthropomorphism affects acceptance and adoption of these agents. However, use is not the endpoint; the more critical question is whether using robots actually improves performance. Existing research has yielded mixed findings, with some reporting gains, null effects, and even losses. Here we addressed this question by conducting a systematic review and meta-analysis of 107 effect sizes from 33 independent studies. We searched an interdisciplinary set of databases (Web of Science, EBSCO, IEEE Xplore, the ACM Digital Library and Engineering Village) for relevant studies. Each study was required to compare higher versus lower anthropomorphic designs on objective measures of human–robot collaborative performance, such as task accuracy, error rate or completion time. First, we found that, on average, higher anthropomorphism significantly improved human–robot collaborative performance (Cohen's $d = 0.44$; 95% CI = [0.24, 0.65]). Second, this benefit was larger for robots without gender cues (vs. gendered robots), for anthropomorphic features conveying task-related (vs. social) information, and for quality-based (vs. speed-based) performance metrics. Overall, this research advances understanding of whether and when robot anthropomorphism shapes human–robot collaborative performance and offers practical implications for robot developers and the organizations that deploy them.

## 1 INTRODUCTION

In artificial intelligence (AI) research, anthropomorphism is widely defined as the extent to which robots are perceived as possessing human-like characteristics [30, 45]. It has become one of the most pivotal design principles in human–robot interactions (HRI), from virtual assistants to humanoid and social robots [22, 32, 44]. For example, in the classic and ubiquitous Turing Test, anthropomorphism is essentially embodied in both the design of the test and the psychology of the human judge [29]. To date, numerous scholars have conducted reviews on this topic (e.g., [4, 21, 31, 45]). Extant meta-analyses have provided support that anthropomorphism seems to a panacea in HRI, leading to positive outcomes such as trust, empathy towards robots, positive affect, rapport [16, 30], usage intention [2], and customer reactions [9].

Yet, these prior studies have largely overlooked the impact of anthropomorphism on human-robot collaborative performance. This omission is understandable because most studies were conducted before the recent waves of AI and robotics development. Today, however, most people report using AI and working alongside robots on a regular basis [37]. Consequently, the central research question has shifted from acceptance (covered by previous meta-analyses) to augmentation [2, 39]. In this research, we defined human–robot collaborative performance as how well a human and a robot perform as a team in accomplishing a shared task, measured through effectiveness and efficiency indicators such as task accuracy, error rate, and completion time [26, 39]. Human-robot collaborative performance therefore directly reflects the functional value of anthropomorphic design in real-world settings, while offering a relatively standardized and quantifiable criterion for comparison across designs, tasks, and settings.

Unlike previous meta-analyses which focus on anthropomorphism’s effects on user acceptance/liking, the findings on human–robot collaborative performance are mixed: some studies show anthropomorphism enhances collaborative performance (e.g., [17, 25, 33]) because anthropomorphism can foster liking and social connection, which in turn reduces cognitive load and uncertainty during collaboration and increases willingness to cooperate. In contrast, others show it impairs performance (e.g., [1, 15]) because anthropomorphism may pull users into an unnecessary social orientation—making them doubt a robot’s professionalism when its look does not fit the task, or withhold key information and spend cognitive resources worrying about the robot’s social judgment. Given these inconsistencies, a meta-analysis is urgently needed to synthesize the existing evidence and provide a clearer picture of whether and when anthropomorphism affects collaborative performance.

To move toward a more integrated theory of anthropomorphism, the purpose of this study is to provide a comprehensive empirical assessment of research on anthropomorphism and human-robot collaborative performance across different fields (e.g., psychology, computer science, education, and information systems). Specifically, we synthesized a total of 107 effect sizes from 33 studies, covering research published between 2000 and June 2025. Our meta-analytic results reveal a significant positive effect of robot anthropomorphism on human-robot collaborative performance, Cohen’s $d = 0.44$, 95% confidence interval (CI) = [0.24, 0.65]; specifically, human–AI teams in the higher anthropomorphism condition achieved better collaboration performance on average than those in the lower anthropomorphism condition. Furthermore, we tested several key boundary conditions, including robot form attributes (i.e., embodiment and gender display), robot functional attributes (i.e., role and informational functionality), and performance metric type, that may moderate the above impact. Notably, we found that robot gender display, informational functionality, and performance metric type significantly moderated the benefits of robot anthropomorphism.

The findings will contribute to the fields of anthropomorphism in HRI. First, our research found that a higher degree of anthropomorphism generally improves human-robot collaboration performance. These findings resolve previous inconsistencies in the literature and thus deepen the understanding of whether anthropomorphism influences human-robot collaboration. Second, we identified important boundary conditions that explain the heterogeneous effects observed across studies. By examining factors related to robot form attributes, robot functional attributes, and performance metric types, we seek to uncover the underlying dynamics of the anthropomorphism–performance link. Our study lays the foundation for a contingency-based perspective on understanding the functions of anthropomorphism in HRI. Third, we offer practical guidance for developers and managers. The results will help managers determine whether to consider anthropomorphism as a key factor influencing collaborative performance, and support developers in making evidence-based design decisions tailored to specific application contexts.

# 2 MATERIALS AND METHODS

## 2.1 Transparency and Openness

The screening process is illustrated in the Preferred Reporting Items for Systematic Reviews and Meta-Analyses (PRISMA) flow diagram (Figure 1). We conducted and reported this meta-analysis in accordance with the PRISMA 2020 statement [27].

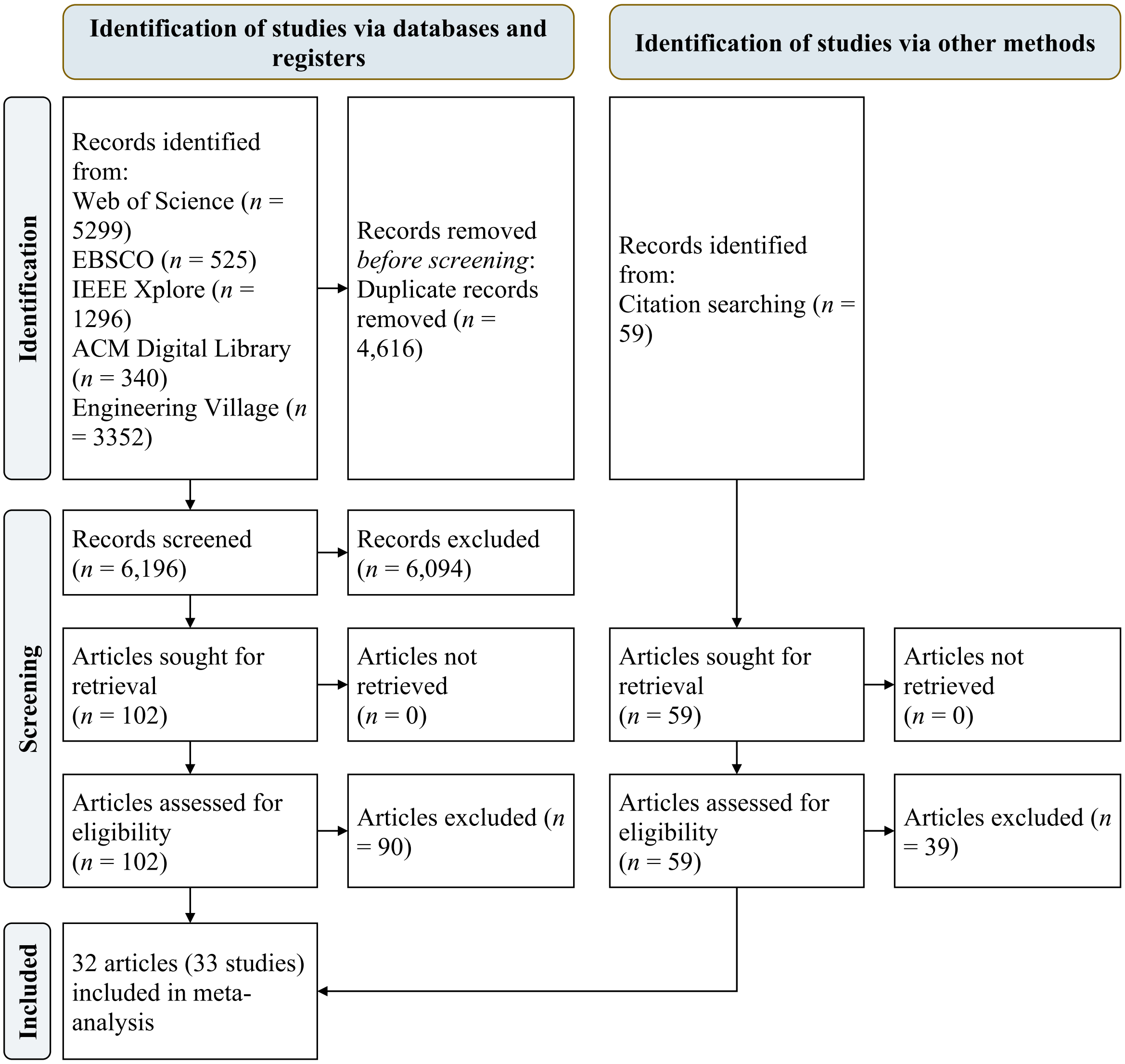

Figure 1: PRISMA Flow Diagram of the Study Selection Process

## 2.2 Literature Search

A systematic literature search was conducted across the following electronic databases: Web of Science, EBSCO, IEEE Xplore, ACM Digital Library, and Engineering Village. The search was performed in June 2025, covering publications from January 2000 to June 2025.

We combined search terms for anthropomorphism and AI using Boolean operators (e.g., OR and AND) to maximize sensitivity to relevant constructs [14, 38]. Specifically, the search strings included: (“anthropomorphize” OR “human features” OR “social presence” OR “anthropomorphically” OR “anthropomorphic” OR “anthropomorphism” OR “Human characteristics” OR “Humanization” OR “Personification”) AND (“artificial intelligence” OR “AI” OR “machine learning” OR “robot” OR “robotic agent” OR “intelligent agent”). The search was applied to abstracts.

In addition to database searches, a supplementary search strategy was employed to ensure the comprehensiveness of our literature coverage. Specifically, we conducted a manual backward search—that is, manually reviewing the reference lists of all included articles to identify earlier studies that may have been missed.

## 2.3 Inclusion and Exclusion Criteria

Studies were included if they met the following criteria: (a) the independent variable involved the robot anthropomorphism; (b) the study reported objective (rather than subjective) human–robot collaborative performance measures, such as task accuracy, error rate, or completion time; (c) the study was published in English; and (d) sufficient statistical information was reported or obtained through author correspondence to compute effect sizes. When studies did not report sufficient statistics, the author teams were contacted via email to request the necessary data. We contacted the author teams of 32 articles in total. Nine teams responded and provided the requested data; the remaining 23 teams either did not respond or were unable to provide the required information. Studies were excluded from the meta-analysis when the authors did not respond or could not supply the necessary statistics.

For the studies identified under the above criteria, we further excluded them if (a) they explicitly focused on human performance in the presence of a robot; and (b) they were review articles, theoretical papers, or qualitative studies.

## 2.4 Screening Process

The initial search yielded a total of 11,042 records. After removing duplicates, 6196 unique records remained for title and abstract screening. The first author first conducted the initial screening following the Active learning for Systematic Reviews (ASReview) screening approach (https://asreview.readthedocs.io/en/stable/lab/installation.html) used in van de Schoot et al. [41] and stopped once saturation was reached. This screening process yielded 102 articles. This author then carefully read the full text of these 102 articles and retained those that met the inclusion criteria, resulting in a final set of 16 papers. The second author double-checked them: 12 articles reached a consistent view, while 4 articles were inconsistent and were excluded after discussion and confirmation by another author.

Next, six scholars and eight doctoral students were each responsible for screening three articles by checking the references for potentially relevant works. The aforementioned two authors double-checked again, which yielded an additional 20 articles for inclusion. After a thorough evaluation of full texts against the inclusion and exclusion criteria, the final sample comprised 32 articles, encompassing 33 independent studies and 107 effect sizes, with a total of approximately 3240 participants. Among the final sample, participants were 37.8% female and 31.8% university students, with a mean age of 38.9 years. All included studies investigated interactions with robots (e.g., humanoid robots, social robots, virtual embodied agents). Thus, our research is robot-focused in its meta-analytic scope.

## 2.5 Coding Decision Contexts

Two authors independently coded all included studies. Each effect size was coded for the independent variable (i.e., the specific manipulation of robot anthropomorphism, recorded verbatim from the original article), the dependent variable (i.e., objective human–robot collaborative performance measures such as task accuracy, error rate, and completion time), and a set of moderator variables. Any discrepancies between the two coders were identified through cross-checking and resolved through discussion until full consensus was reached.

Effect sizes were computed as standardized mean differences (Cohen's $d$). When means and standard deviations were available, Cohen's $d$ was calculated directly; otherwise, effect sizes were derived from other reported test statistics (e.g., $t$ values, $F$ values, chi-square, or correlation coefficients). Positive values indicated that higher robot anthropomorphism led to better collaborative performance. For studies with three or more experimental conditions, all possible pairwise comparisons were computed and treated as separate effect sizes [34]; the resulting dependency was handled through the multilevel modeling approach described below [40].

To examine heterogeneity in effect sizes, we examined a set of moderators (a) robot form attributes, (b) robot functional attributes, and (c) performance metric type. Additionally, we coded study and sample characteristics (i.e., publication type, sample type, percentage of women, and mean age) to explore their potential moderating effects in our analyses.

*Robot form attributes.* Two variables were coded in this category. (1) *Robot embodiment* was coded as virtual (a screen-based or software agent), or others (such as physical or mixed). (2) *Robot gender display* was coded based on explicit design features reported in the original studies, such as voice, name, appearance, or stated gender identity. Two categories were identified: gender display (explicitly designed or described as female or male) and no-gender display (ambiguous gender presentation or gender not specified).

*Robot functional attributes.* Two variables were coded in this category. (1) *Robot role* was coded as low autonomy (the robot served as an instrument under the user's direct control) or high autonomy (the robot worked alongside the user as a peer partner or guided the user in a supervisory capacity). (2) *Informational functionality* was coded as task-related (anthropomorphic features conveyed task-relevant information, such as using facial expressions to signal task progress or head movements to indicate confirmation) or social-related (anthropomorphic features served primarily social or aesthetic purposes without directly conveying task-related information, such as a friendly appearance or polite greetings).

*Performance metric type.* Each performance measure was classified as either quality-based or speed-based, reflecting the distinction between effectiveness and efficiency. Quality-based metrics captured the accuracy, correctness, or overall quality of task outcomes (e.g., task accuracy, error rate, decision quality). Speed-based metrics captured the temporal efficiency of task execution (e.g., completion time, response time).

## 2.6 Statistical Analysis

*Effect size and variance calculations.* We calculated Cohen's $d$ as the effect size. To obtain more precise pooled estimates, we weighted effect sizes by the inverse of their sampling variance, such that effect sizes with smaller sampling variances received greater weight [3, 12]. Because the included studies used both between-subjects and within-subjects designs, we followed Morris and DeShon [23] and computed the sampling variance of each effect size separately by design. Specifically, the within-subjects formula requires the pretest-posttest correlation, but this correlation was rarely reported. As in prior research [8, 10], we therefore assumed it to be 0.50.

*Meta-analytic model.* Because most studies contributed multiple effect sizes derived from the same sample, these effect sizes were statistically dependent. We used a two-level random-effects meta-analytic model, implemented using the *metafor* package (version 5.0-1) in R, to account for the dependence among effect sizes [11]. Specifically, we partitioned the variability in the observed effect sizes into two components: sampling variance (Level 1) and between-sample variance (Level 2). We estimated the variance components using restricted maximum likelihood (REML; [42]).

*Heterogeneity indices.* We assessed heterogeneity among effect sizes using $Q$ statistic and the $I^2$ statistic [3]. A significant $Q$ statistic indicates the presence of heterogeneity. The $I^2$ statistic represents the proportion of total observed variance attributable to between-study heterogeneity rather than sampling error.

*Publication bias analyses.* To assess potential publication bias, we used three complementary methods: contour-enhanced funnel plot, Egger's test, and $p$-curve analysis. First, a contour-enhanced funnel plot display effect sizes against their standard errors, with contours denoting different levels of statistical significance ($p < 0.10$, $p < 0.05$, and $p < 0.01$). Publication bias may be indicated when asymmetry in the funnel plot is concentrated in regions of nonsignificance [28]. Second, Egger's test formally evaluates funnel plot asymmetry; a statistically significant result ($p < 0.05$) indicates asymmetry that may be consistent with publication bias [7]. We generated contour-enhanced funnel plots and conducted Egger's test using the *metafor* package (version 5.0-1) in R [43]. Third, $p$-curve analysis examines the distribution of statistically significant $p$ values. A right-skewed $p$-curve indicates evidential value and is less consistent with selective reporting, which may contribute to publication bias [35]. We conducted a $p$-curve analysis using P-curve App 4.10 (https://www.p-curve.com/app4/).

*Moderator analyses.* We conducted meta-regression analyses to examine potential moderators. Following previous research [5], continuous moderators were mean-centered before being entered into the models, whereas categorical moderators were dummy-coded and modeled using a no-intercept specification, such that each coefficient represented the estimated effect size for the corresponding category. Differences between categories were evaluated using pairwise $Z$ tests of the regression coefficients. Each potential moderator was examined separately in a meta-regression model to assess whether it explained variability in effect sizes.

# 3 RESULTS

## 3.1 Publication Bias Analyses

First, the contour-enhanced funnel plot showed some asymmetry (Figure 2). However, the apparent missing studies were not concentrated in regions of statistical nonsignificance. Thus, the observed asymmetry was not clearly consistent with publication bias. Second, Egger’s test was nonsignificant ($Z = 1.37$, $p = 0.17$), providing no statistical evidence of funnel plot asymmetry. Finally, as shown in Figure 3, the $p$-value distribution was right-skewed ($Z_{Full} = -10.23$, $p < 0.001$; $Z_{Half} = -10.85$, $p < 0.001$), suggesting that the significant findings were unlikely to be driven primarily by selective reporting. Taken together, these results provide no clear evidence that publication bias substantially affected the present meta-analytic findings.

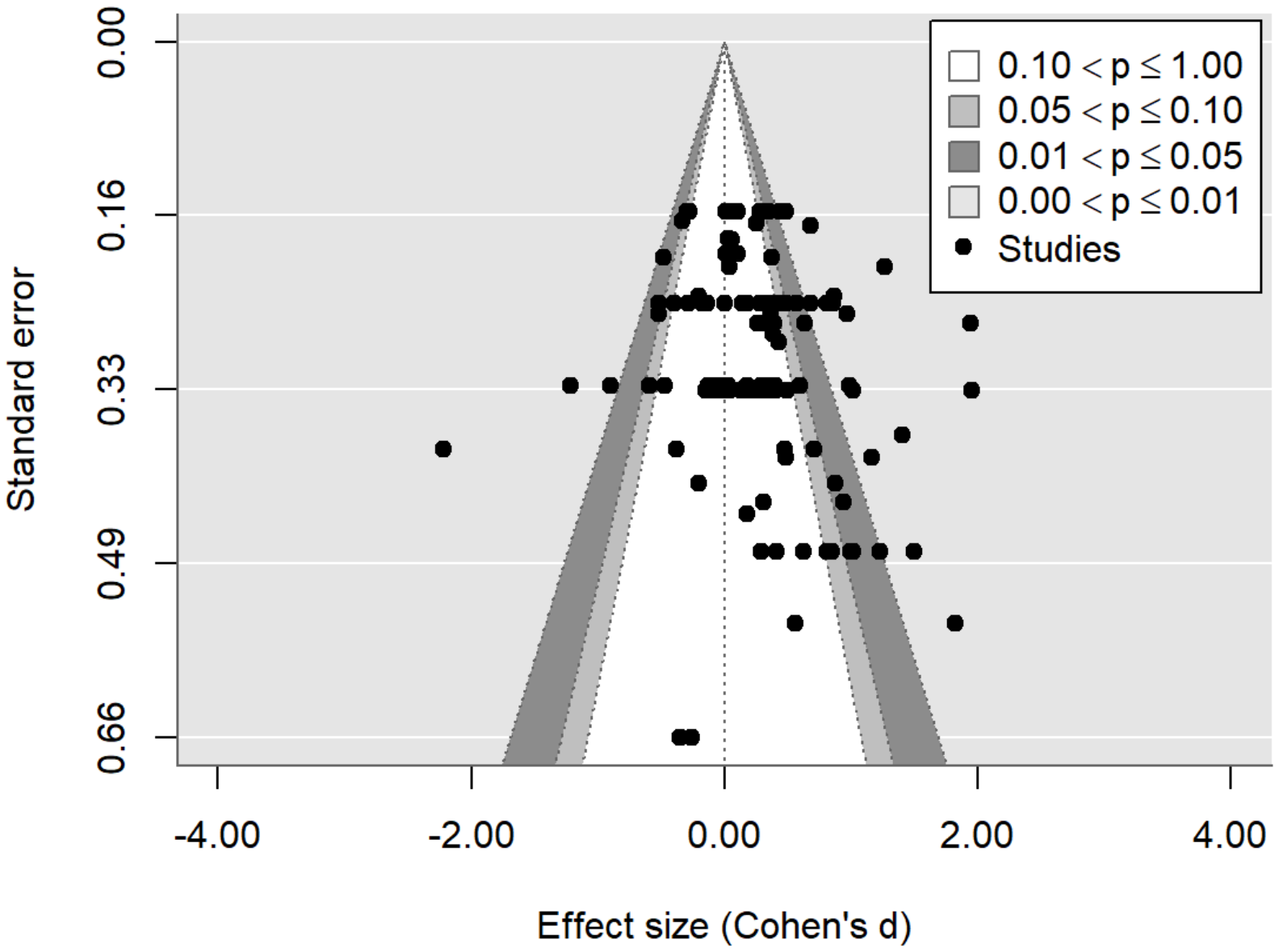

Figure 2: Contour-Enhanced Funnel Plot

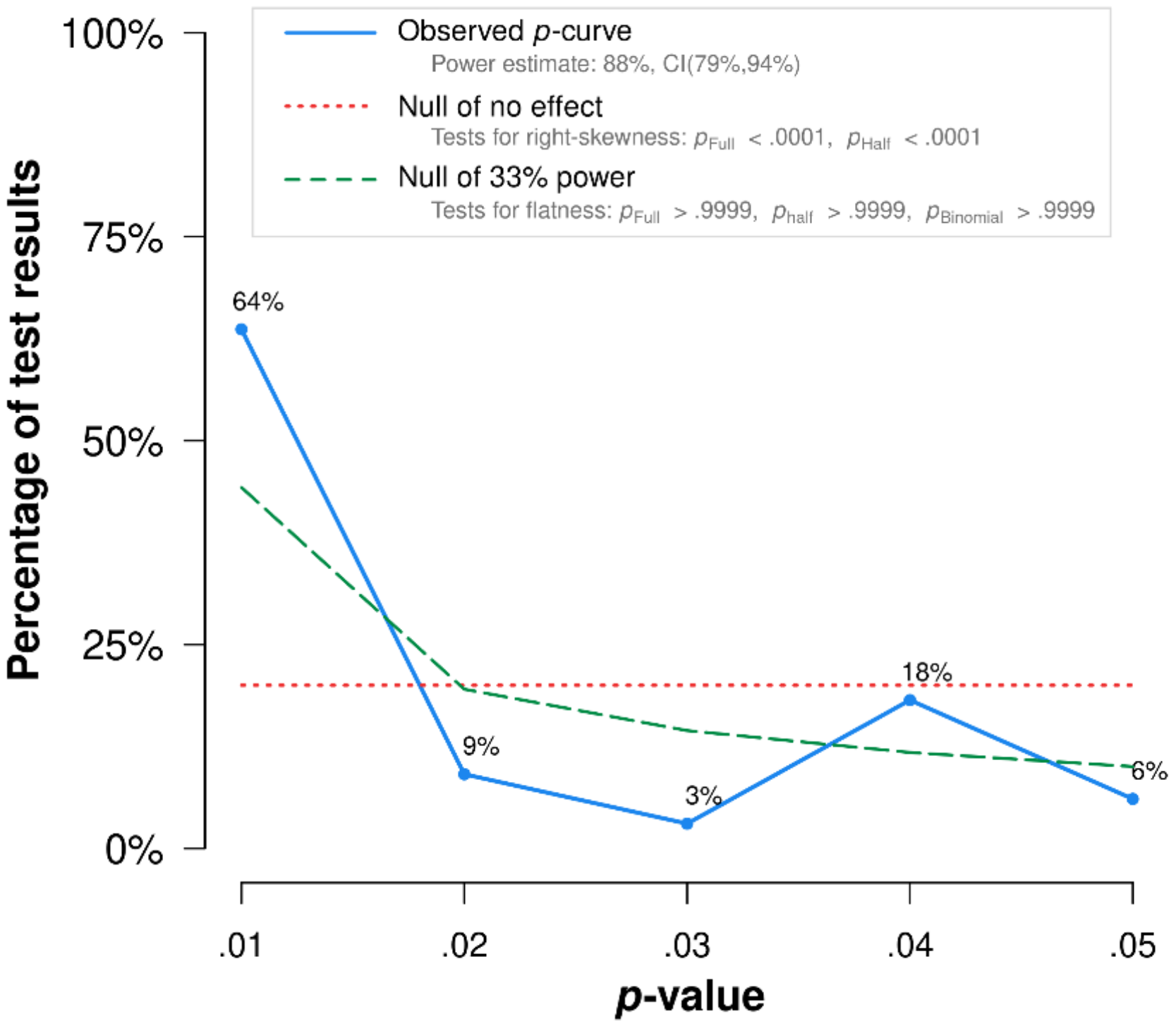

Figure 3: P-Curve Plot

## 3.2 Overall Effect Analysis

Our meta-analysis of 107 effect sizes from 33 studies ($N = 3,240$) revealed a significant positive effect of robot anthropomorphism on human–robot collaborative performance ($d = 0.44$, 95% CI = [0.24, 0.65], 80% CV = [0.31, 0.57]; see Table 1). The heterogeneity test indicated substantial variability in effect sizes, $Q(106) = 517.00$, $p < 0.001$, $I^2 = 81.48\%$. This substantial heterogeneity suggests that the effect may vary across studies. We therefore conducted moderator analyses to examine potential sources of this variability.

Table 1: Overall Effect Analyses

| $k_{sample}$ | $k$ | $N$ | $d$ | $SD$ | 95% CI | 80% CV | $Q$ | $I^2$ |
| --- | --- | --- | --- | --- | --- | --- | --- | --- |
| 33 | 107 | 3240 | 0.44 | 0.55 | [0.24, 0.65] | [0.31, 0.57] | $517.00^{***}$ | 81.48% |

*Note.* $k_{sample}$ = number of samples at level 2; $k$ = number of effect sizes at level 1; $N$ = number of participants at level 1; $d$ = Cohen's $d$; $SD$ = standard deviation of Cohen's $d$; $Q$ = $Q$ statistic; CI = confidence interval; CV = credibility interval; $I^2$ = percentage of the total variability due to heterogeneity.

### 3.3 Moderating Effects Analyses

The results of the moderator analyses are presented in Table 2. The upper half of Table 2 presents exploratory analyses of the potential moderating effects of study and sample characteristics. The lower half of Table 2 presents the meta-regression results for the focal moderators. Figure 4 presents the effect-size estimates for the different groups of the significant moderators.

*Exploratory moderators.* The results indicated no significant moderating effects of publication type, percentage of women, and mean age. However, the moderating effect of sample type was significant (Figure 4A). The effect size was significantly larger ($b_{\text{diff}} = 0.42$, 95% CI = [0.03, 0.81]) in student samples ($b = 0.68$, 95% CI = [0.39, 0.97]) than in non-student samples ($b = 0.26$, 95% CI = [0.00, 0.51]).

*Robot form attributes.* We examined the moderating roles of (a) robot embodiment and (b) robot gender display. For robot embodiment, effect sizes did not differ significantly ($b_{\text{diff}} = -0.16$, 95% CI = [−0.47, 0.14]) between virtual robot embodiment ($b = 0.32$, 95% CI = [0.02, 0.63]) and other robot embodiment ($b = 0.48$, 95% CI = [0.26, 0.71]), indicating that the effect of anthropomorphism on human-robot collaborative performance was comparable across robot embodiment. In contrast, robot gender display significantly moderated this relationship (Figure 4B). The effect size was significantly smaller ($b_{\text{diff}} = -0.51$, 95% CI = [−0.93, −0.09]) for gendered robots ($b = 0.08$, 95% CI = [−0.27, 0.43]) than non-gendered robot ($b = 0.59$, 95% CI = [0.36, 0.82]).

*Robot functional attributes.* We further examined the moderating roles of (a) robot role and (b) informational functionality. Regarding robot role, effect sizes did not differ significantly ($b_{\text{diff}} = -0.40$, 95% CI = [−0.92, 0.12]) between high-autonomy ($b = 0.37$, 95% CI = [0.15, 0.59]) and low-autonomy robot role ($b = 0.77$, 95% CI = [0.30, 1.23]), suggesting that the relationship between anthropomorphism and human-robot collaborative performance was not contingent on robot role. In contrast, informational functionality significantly moderated this relationship (Figure 4C). The effect was stronger for task-related ($b = 0.54$, 95% CI = [0.32, 0.76]) than for social-related informational functionality ($b = 0.34$, 95% CI = [0.11, 0.56]), with a significant between-group difference ($b_{\text{diff}} = 0.20$, 95% CI = [0.01, 0.39]).

*Performance metric type.* Performance metric type significantly moderated the effect of anthropomorphism on human-robot collaborative performance. Specifically, effect sizes differed significantly ($b_{\text{diff}} = 0.33$, 95% CI = [0.09, 0.57]) between quality-based ($b = 0.61$, 95% CI = [0.37, 0.86]) and speed-based performance metrics ($b = 0.28$, 95% CI = [0.04, 0.52]), with a significantly stronger effect observed for quality-based performance metrics (Figure 4D).

Table 2: Meta-Regression Results for Moderators

| Moderator | $b$ | $SE$ | $Z$ | $p$ | 95% CI |
|---|---|---|---|---|---|
| **Publication type** | | | | | |
| Conference | 0.59 | 0.15 | 3.84 | 0.000 | [0.29, 0.89] |
| Journal | 0.32 | 0.14 | 2.31 | 0.021 | [0.05, 0.59] |
| Difference | 0.27 | 0.21 | 1.29 | 0.198 | [−0.14, 0.67] |
| **Sample type** | | | | | |
| Students | 0.68 | 0.15 | 4.55 | 0.000 | [0.39, 0.97] |
| Non-student | 0.26 | 0.13 | 1.96 | 0.050 | [0.00, 0.51] |
| Difference | 0.42 | 0.20 | 2.13 | 0.033 | [0.03, 0.81] |
| Percentage of women | −0.45 | 0.55 | −0.82 | 0.414 | [−1.53, 0.63] |
| Mean age | −0.00 | 0.01 | −0.32 | 0.752 | [−0.02, 0.01] |
| **Robot embodiment** | | | | | |
| Virtual | 0.32 | 0.16 | 2.08 | 0.038 | [0.02, 0.63] |
| Others | 0.48 | 0.11 | 4.29 | 0.000 | [0.26, 0.71] |
| Difference | −0.16 | 0.16 | −1.04 | 0.300 | [−0.47 0.14] |
| **Robot gender display** | | | | | |
| Gender display | 0.08 | 0.18 | 0.44 | 0.659 | [−0.27, 0.43] |
| No-gender display | 0.59 | 0.12 | 5.10 | 0.000 | [0.36, 0.82] |
| Difference | −0.51 | 0.21 | −2.41 | 0.016 | [−0.93, −0.09] |
| **Robot role** | | | | | |
| High autonomy | 0.37 | 0.11 | 3.25 | 0.001 | [0.15, 0.59] |
| Low autonomy | 0.77 | 0.24 | 3.23 | 0.001 | [0.30, 1.23] |
| Difference | −0.40 | 0.26 | −1.52 | 0.129 | [−0.92, 0.12] |
| **Informational functionality** | | | | | |
| Task-related | 0.54 | 0.11 | 4.78 | 0.000 | [0.32, 0.76] |
| Social-related | 0.34 | 0.11 | 2.96 | 0.003 | [0.11, 0.56] |
| Difference | 0.20 | 0.10 | 2.02 | 0.044 | [0.01, 0.39] |
| **Performance metric type** | | | | | |
| Quality-based | 0.61 | 0.12 | 4.95 | 0.000 | [0.37, 0.86] |
| Speed-based | 0.28 | 0.12 | 2.32 | 0.020 | [0.04, 0.52] |
| Difference | 0.33 | 0.12 | 2.73 | 0.006 | [0.09, 0.57] |

*Note.* For the categorical moderators (i.e., publication type, sample type, robot embodiment, informational functionality, robot role, robot gender display, and performance metric type), $k_{\text{sample}} = 33$, $k = 107$, $N = 3240$; for the continuous moderators, gender percent (women), $k_{\text{sample}} = 31$, $k = 93$, $N = 2736$, and age average, $k_{\text{sample}} = 25$, $k = 69$, $N = 2293$; $b$ = unstandardized metaregression coefficient; $SE$ = standard error; $Z$ = $Z$ statistic; $p$ = significance level for the $Z$ statistic; CI = confidence interval; $k_{\text{sample}}$ = number of samples at level 2; $k$ = number of effect sizes at level 1; $N$ = number of participants at level 1.

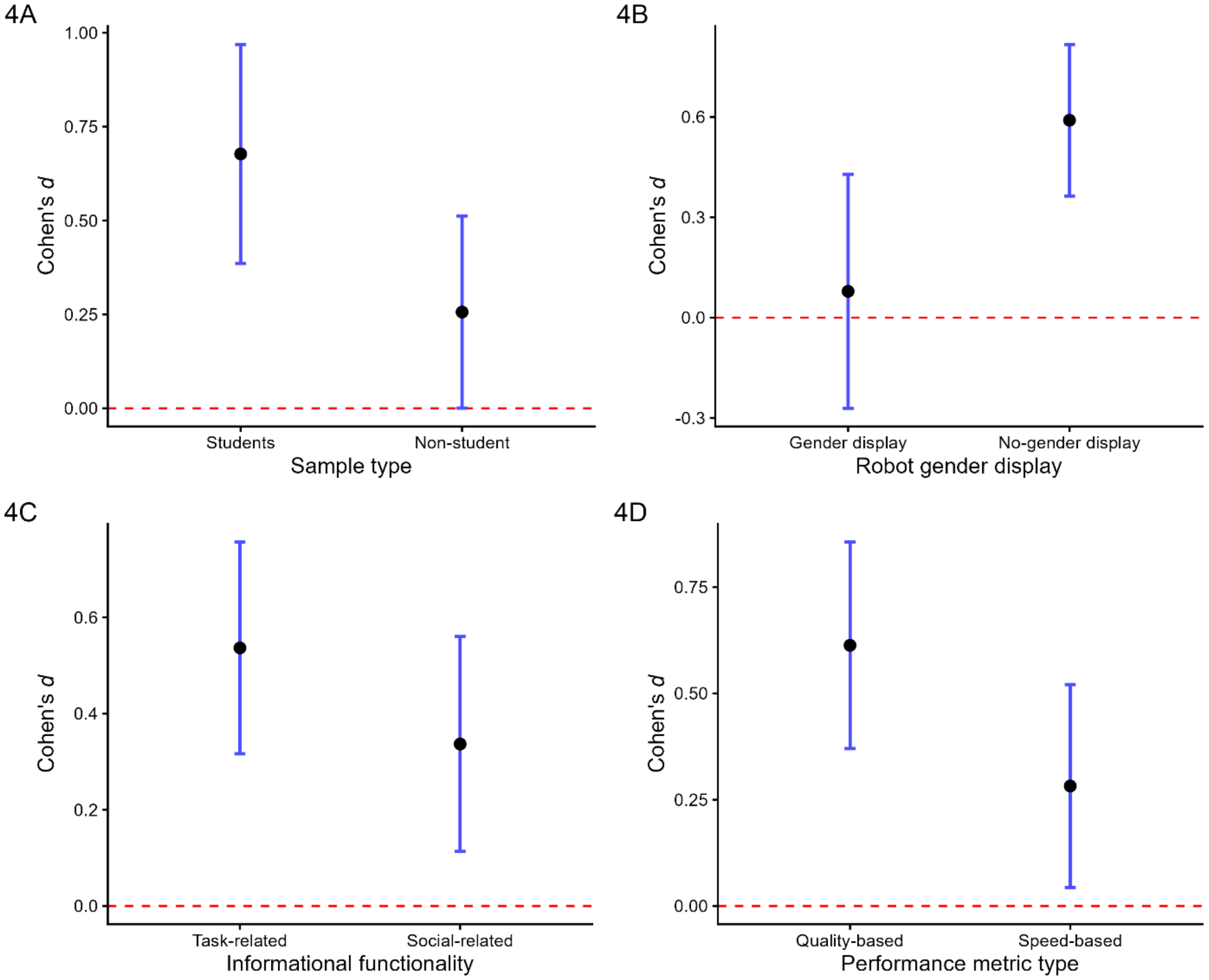

Figure 4: Plots of Significant Moderating Effects

# 4 DISCUSSION

## 4.1 Overall Effects

Through a systematic analysis of robot anthropomorphism, our study reveals that anthropomorphic design significantly enhances users’ collaborative performance in human-robot teams. We attribute this effect to the following reasons. Anthropomorphism functions as a salient social cue that brings about the benefits derived from information exchange in human–robot collaboration [13, 20, 33]. Specifically, it activates a ready and willing to cooperate mindset in users and enables them to form more accurate expectations regarding the robot’s behavior throughout the collaborative process [34, 38, 40, 41], thereby facilitating a more effective entry into the interaction. In informational terms, anthropomorphic cues reduce the ambiguity inherent in interpreting a robot’s communicative signals. Users can draw on familiar social scripts to encode and decode the robot’s intentions, which lowers the cognitive effort required to make sense of its messages and increases the likelihood that collaboration-relevant information is accurately transmitted, received, and acted upon. As a result, anthropomorphism does not merely make the robot appear more sociable; it renders the information communication more fluent and less error-prone, thereby facilitating a more effective entry into the interaction.

The existing literature, in fact, presents a contradictory portrait of anthropomorphism's utility in human-robot collaborative performance. On the one hand, several studies suggest that anthropomorphic robots can outperform their non-anthropomorphic counterparts to enhance collaborative performance (e.g., [17, 25, 33]). On the other hand, a nontrivial stream of research reports negligible or even detrimental effects on performance (e.g., [1, 15]). The contrasting findings raise important questions: Does robot anthropomorphism (higher vs. lower) indeed improve human–robot collaborative performance, and to what extent? While Roesler et al. [30] provided a valuable initial attempt to synthesize the fragmented literature on anthropomorphism and performance through a meta-analysis of a limited set of studies, their study is subject to several important limitations. First, the literature search ended in early 2020, and most of the included studies were conducted well before the widespread adoption of advanced social robot platforms. As a result, their meta-analysis may not fully capture more recent empirical developments —particularly those leveraging AI-driven robots with improved social interaction capabilities. Second, and more critically, their meta-analysis aggregated dependent variables across a broad spectrum of outcomes, including subjective measures alongside objective performance measures. This aggregation across conceptually distinct constructs obscures the unique role of anthropomorphism in shaping task performance specifically — a distinction that is theoretically meaningful yet empirically underexplored. Indeed, the task performance category of indicators contains only 23 effect sizes, which further underscores how limited the empirical basis for this theoretically important distinction remains.

The present study offers a more comprehensive and theoretically refined perspective on this issue. In contrast to prior work, our investigation incorporates empirical evidence published through 2025, ensuring that our conclusions reflect the current state of the art in HRI research. We also focus exclusively on objective collaborative performance outcomes, excluding subjective rating scales to avoid common method bias and social desirability effects. By adopting this focused approach, this research provides a cleaner (i.e., less confounded) estimate of anthropomorphism's performance utility than previous meta-analytic syntheses have afforded.

Notably, this finding is directionally consistent with the prior finding of Roesler et al. [30], although they reported a nonsignificant positive effect of anthropomorphic design features on performance in human–robot joint tasks, whereas we observed a significant positive effect. We attribute this discrepancy primarily to differences in measurement focus, the number of studies included, and the temporal advancement of the empirical base. The inclusion of this more recent evidence likely yields a more ecologically valid estimate of anthropomorphism's utility in contemporary human–AI teamwork.

Beyond the baseline effects of robot anthropomorphism, it is critical to identify the boundary conditions that amplify or weaken its impact on human–robot collaborative performance. In this study, we examined a series of potential moderators, including robot form attributes (i.e., embodiment and gender display), robot functional attributes (i.e., role and informational functionality), and performance metric type.

## 4.2 Moderating Effects of Robot Form Attributes

Regarding robot form attributes, the two variables yielded divergent results: Robot embodiment did not significantly moderate the effect, whereas robot gender display did. For robot embodiment, although the descriptive pattern suggested that virtual robots benefited less from anthropomorphism than other formats (i.e., physical or mixed embodiments), this difference did not reach statistical significance. A possible explanation is that the virtual format suffered from reduced social presence, attenuating the advantages of anthropomorphism. Unlike physical robots that occupy shared space and afford tangible cues, virtual agents are mediated through screens, limiting co-presence and mutual awareness [24]. However, this difference was not statistically significant and warrants further investigation.

The significant moderating role of robot gender display is noteworthy. Anthropomorphism yielded substantial performance benefits when robots carried no gender cues, whereas the effect was small and non-significant for explicitly gendered robots, whether male or female. Although anthropomorphism itself offers collaboration-facilitating information, the robot’s gender display attenuates this effect: gender cues impose an informational cost, as they are potentially misleading and readily elicit gender bias. It is plausible that anthropomorphic gender cues activate spontaneous stereotype-based evaluations [6], given that gender constitutes one of the most salient and chronically accessible social categories. For instance, male-gendered robots may be associated with agency and assertiveness, whereas female-gendered robots may evoke communal but competence-ambiguous expectations. All these stereotypes may become disadvantageous when they diverge from the instrumental nature of HRI. Conversely, the absence of gender cues may circumvent stereotype activation, preserving the robot’s perceived objectivity and functional reliability.

## 4.3 Moderating Effects of Robot Functional Attributes

Our findings reveal that the performance benefits of robot anthropomorphism are significantly moderated by informational functionality, but not by robot role. Regarding robot roles, anthropomorphism benefited collaborative performance regardless of whether the robot operated with low autonomy (i.e., as a tool under the user’s direct control) or high autonomy (i.e., as a collaborator or instructor), with no significant difference between the two. This suggests that altering the robot’s role relative to the human user may do little to change the returns of anthropomorphic design. The performance benefits appear to hold whether the robot serves as a controllable instrument or as a more autonomous partner.

Regarding robots’ informational functionality, robot anthropomorphism produced more pronounced performance benefits when accompanied by task-related functionality than by social-related functionality. This result suggests that the effectiveness of anthropomorphic design is contingent upon the functional relevance of the cues it enhances. Indeed, task-related information provided by the robot is highly beneficial: it amplifies the returns to anthropomorphism by directly supporting collaboration, thereby strengthening its positive effect. Specifically, task-related cues — such as task-relevant feedback and operational guidance — directly address users’ cognitive needs during collaborative tasks. When paired with such task-related informational content, anthropomorphic features increase the clarity, credibility, and persuasiveness of the information. Users perceive the robot as more competent but also as more transparent and trustworthy, which in turn facilitates smoother task execution and better performance outcomes [19]. In contrast, social-related cues — including polite greetings, emotional expressions, or rapport-building statements — target users’ affective needs rather than their task-oriented goals. While such cues can enhance likeability and hedonic experience, they bear less direct relevance to the instrumental demands of human–robot collaboration, meaning that anthropomorphism may offer less performance benefit than task-related cues do.

## 4.4 Moderating Effects of Performance Metric Type

Our findings reveal that the performance benefits of robot anthropomorphism are more pronounced in quality-based performance metrics than in speed-based performance metrics. This interpretation centers on the essential distinction between the two types of indicators: quality-based metrics reward the depth and correctness of collaboration, whereas speed-based metrics reward sheer efficiency, and they thus capture different facets of collaborative performance, with the effect being less pronounced for some indicators.

One possible explanation is that quality-based outcomes are particularly sensitive to how accurately users interpret and use information from the robot. Anthropomorphic cues may facilitate this exchange, helping users avoid errors and improve task outcomes. Their influence on completion time is less pronounced, which may reflect that completion time is also shaped by other factors, such as the sequence and pace of task execution. This explanation is consistent with our account of the overall effect, but the underlying process was not tested directly.

### 4.5 Limitations and Future Directions

A few limitations of our meta-analysis deserve attention. First, although our meta-analysis encompassed a broad range of human–robot collaborative contexts, the vast majority of included studies featured robotic systems, with a notable scarcity of research involving large language models (LLMs). Consequently, the generalizability of our findings to generative AI remains uncertain, and caution should be exercised when extrapolating these results to LLM-based interactions. Yet, as the field advances and methodological tools mature, future research should investigate whether the beneficial effects identified in our meta-analysis can be extended to LLMs. Such inquiries will be essential for determining the boundary conditions of our findings in an era increasingly defined by generative AI.

Second, for our main effect, we offered an information-based logical explanation—namely, that anthropomorphism operates by enhancing the exchange of collaboration-relevant information. As the literature accumulates, future research can further test the mechanisms underlying this account, for instance by directly measuring information processing, expectation formation, and interpretive ambiguity during HRI [18, 36]. Likewise, for the significant boundary conditions—such as robot gender display, robot informational functionality, and performance metric type—the reasons we identified for their significance reflect our interpretive logic and may not fully capture the underlying phenomena. For example, the moderating role of performance metric type may involve task framing, accountability, or evaluation apprehension. Future research could therefore further probe these mechanisms, ideally with designs that directly measure and test the proposed mediating processes.

Third, the effect of robot anthropomorphism on human–robot collaborative performance exhibited substantial heterogeneity across the included studies, which we sought to address by examining a comprehensive set of potential moderators. Despite these efforts, unexplained variance remained, suggesting that additional moderators — beyond those we were able to test — may be operative. During the coding process, we attempted to extract several supplementary variables that could plausibly influence anthropomorphic effects, such as task complexity (e.g., simple vs. complex tasks) and user individual differences (e.g., prior experience with robots, technology readiness, or dispositional anthropomorphism). However, the vast majority of primary studies did not report sufficient information on these variables, precluding their inclusion as moderators in our analyses. This omission is not uncommon in emerging fields, where studies tend to focus on main effects rather than contextual or individual-difference factors [16, 30]. Future work could examine whether these factors moderate anthropomorphism's impact on collaboration.

## REFERENCES

[1] Omri Avioz-Sarig, Samuel Olatunji, Vardit Sarne-Fleischmann, and Yael Edan. 2021. Robotic system for physical training of older adults. *International Journal of Social Robotics* 13, 5 (August 2021), 1109–1124. https://doi.org/10.1007/s12369-020-00697-y

[2] Markus Blut, Cheng Wang, Nancy V. Wünderlich, and Christian Brock. 2021. Understanding anthropomorphism in service provision: A meta-analysis of physical robots, chatbots, and other AI. *Journal of the Academy of Marketing Science* 49, 4 (July 2021), 632–658. https://doi.org/10.1007/s11747-020-00762-y

[3] Michael Borenstein, Larry V. Hedges, Julian P. T. Higgins, and Hannah R. Rothstein. 2021. *Introduction to Meta-Analysis* (2nd ed.). Wiley. https://doi.org/10.1002/9781119558378

[4] Rijul Chaturvedi, Sanjeev Verma, Vartika Srivastava, and Shailesh Sampat Khot. 2025. Exploring the frontier of anthropomorphism in AI agents: Trends and way forward. *Business and Society Review* 130, 1 (March 2025), 42–80. https://doi.org/10.1111/basr.70002

[5] Hyewon Choi, Youngjae Cha, Michael E. McCullough, Nicholas A. Coles, and Shigehiro Oishi. 2025. A meta-analysis of the effectiveness of gratitude interventions on well-being across cultures. *Proceedings of the National Academy of Sciences* 122, 28 (July 2025), e2425193122. https://doi.org/10.1073/pnas.2425193122

[6] Alice H. Eagly and Wendy Wood. 2012. Social role theory. In *Handbook of Theories of Social Psychology*, Vol. 2, Paul A. M. Van Lange, Arie W. Kruglanski, and E. Tory Higgins (Eds.). SAGE, 458–476. https://doi.org/10.4135/9781446249222.n49

[7] Matthias Egger, George Davey Smith, Martin Schneider, and Christoph Minder. 1997. Bias in meta-analysis detected by a simple, graphical test. *BMJ* 315, 7109 (September 1997), 629–634. https://doi.org/10.1136/bmj.315.7109.629

[8] N. Foley, M. Murie-Fernandez, M. Speechley, K. Salter, K. Sequeira, and R. Teasell. 2010. Does the treatment of spastic equinovarus deformity following stroke with botulinum toxin increase gait velocity? A systematic review and meta-analysis. *European Journal of Neurology* 17, 12 (December 2010), 1419–1427. https://doi.org/10.1111/j.1468-1331.2010.03084.x

[9] Katja Gelbrich, Holger Roschk, Sandra Miederer, and Alina Kerath. 2026. Automated versus human agents: A meta-analysis of customer responses to robots, chatbots, and algorithms and their contingencies. *Journal of Marketing* 90, 2 (March 2026), 1–26. https://doi.org/10.1177/00222429251344139

[10] Abhishek Ghosh, Sanjana Kathiravan, Pranshu Singh, Babita Sharma, Surabhi Gupta, and Renjith R. Pillai. 2023. Efficacy of brief interventions for comorbid substance misuse in patients on opioid agonist treatment: A systematic review and meta-analysis. *Journal of Addiction Medicine* 17, 2 (March 2023), e78–e86. https://doi.org/10.1097/adm.0000000000001058

[11] Janaki Gooty, George C. Banks, Andrew C. Loignon, Scott Tonidandel, and Courtney E. Williams. 2021. Meta-analyses as a multi-level model. *Organizational Research Methods* 24, 2 (April 2021), 389–411. https://doi.org/10.1177/1094428119857471

[12] Larry V. Hedges and Ingram Olkin. 1985. *Statistical Methods for Meta-Analysis*. Academic Press. https://doi.org/10.1016/C2009-0-03396-0

[13] Chien-Ming Huang and Andrea L. Thomaz. 2010. Joint attention in human-robot interaction. In *Dialog with Robots: Papers from the AAAI Fall Symposium* (Technical Report FS-10-05). AAAI Press, 32–37. https://cdn.aaai.org/ocs/2173/2173-9657-1-PB.pdf

[14] Drexler James, Elie ChingYen Yu, Yilin Wang, and Mariola Moeyaert. 2025. Internalized racism and personal self-esteem among ethnoracial minoritized groups: A meta-analytic review. *Psychological Bulletin* 151, 12 (December 2025), 1448–1485. https://doi.org/10.1037/bul0000508

[15] Sara Kiesler, Aaron Powers, Susan R. Fussell, and Cristen Torrey. 2008. Anthropomorphic interactions with a robot and robot-like agent. *Social Cognition* 26, 2 (April 2008), 169–181. https://doi.org/10.1521/soco.2008.26.2.169

[16] Stefanie Helene Klein. 2025. The effects of human-like social cues on social responses towards text-based conversational agents—a meta-analysis. *Humanities and Social Sciences Communications* 12, 1 (August 2025), 1322. https://doi.org/10.1057/s41599-025-05618-w

[17] Sinem Kuz, Alexander Mertens, and Christopher M. Schlick. 2018. Anthropomorphic motion control of a gantry robot in assembly cells. *Theoretical Issues in Ergonomics Science* 19, 6 (November 2018), 738–751. https://doi.org/10.1080/1463922x.2018.1484528

[18] Minae Kwon, Malte F. Jung, and Ross A. Knepper. 2016. Human expectations of social robots. In *2016 11th ACM/IEEE International Conference on Human-Robot Interaction (HRI)*. IEEE, 463–464. https://doi.org/10.1109/HRI.2016.7451807

[19] John D. Lee and Katrina A. See. 2004. Trust in automation: Designing for appropriate reliance. *Human Factors* 46, 1 (2004), 50–80. https://doi.org/10.1518/hfes.46.1.50.30392

[20] HeSen Li, YiZhuo Hou, WeiCheng Pan, Hong Chen, JunPeng Gai, and LiYan Bu. 2026. Exploring the impact of anthropomorphism in AI navigation systems on elderly users’ efficiency, trust, satisfaction, and cognitive load. *International Journal of Human–Computer Interaction* 42, 3 (February 2026), 1503–1522. https://doi.org/10.1080/10447318.2025.2524499

[21] Mengjun Li and Ayoung Suh. 2022. Anthropomorphism in AI-enabled technology: A literature review. *Electronic Markets* 32, 4 (December 2022), 2245–2275. https://doi.org/10.1007/s12525-022-00591-7

[22] Miriam Lind. 2025. Alexa’s agency: A corpus-based study on the linguistic attribution of humanlikeness to voice user interfaces. *AI & Society* 40, 6 (August 2025), 4619–4633. https://doi.org/10.1007/s00146-025-02243-8

[23] Scott B. Morris and Richard P. DeShon. 2002. Combining effect size estimates in meta-analysis with repeated measures and independent-groups designs. *Psychological Methods* 7, 1 (2002), 105–125. https://doi.org/10.1037/1082-989x.7.1.105

[24] Kristine L. Nowak and Frank Biocca. 2003. The effect of the agency and anthropomorphism on users’ sense of telepresence, copresence, and social presence in virtual environments. *Presence: Teleoperators and Virtual Environments* 12, 5 (October 2003), 481–494. https://doi.org/10.1162/105474603322761289

[25] Linda Onnasch, Paul Schweidler, and Maximilian Wieser. 2023. Effects of predictive robot eyes on trust and task performance in an industrial cooperation task. In *Companion of the 2023 ACM/IEEE International Conference on Human-Robot Interaction*. Association for Computing Machinery, New York, NY, USA, 442–446. https://doi.org/10.1145/3568294.3580123

[26] Sonja K. Ötting, Lisa Masjutin, Jochen J. Steil, and Günter W. Maier. 2022. Let’s work together: A meta-analysis on robot design features that enable successful human–robot interaction at work. *Human Factors* 64, 6 (September 2022), 1027–1050. https://doi.org/10.1177/0018720820966433

[27] Matthew J. Page, Joanne E. McKenzie, Patrick M. Bossuyt, Isabelle Boutron, Tammy C. Hoffmann, Cynthia D. Mulrow, Larissa Shamseer, Jennifer M. Tetzlaff, Elie A. Akl, Sue E. Brennan, Roger Chou, Julie Glanville, Jeremy M. Grimshaw, Asbjørn Hróbjartsson, Manoj M. Lalu, Tianjing Li, Elizabeth W. Loder, Evan Mayo-Wilson, Steve McDonald, Luke A. McGuinness, Lesley A. Stewart, James Thomas, Andrea C. Tricco, Vivian A. Welch, Penny Whiting, and David Moher. 2021. The PRISMA 2020 statement: An updated guideline for reporting systematic reviews. *BMJ* 372 (March 2021), n71. https://doi.org/10.1136/bmj.n71

[28] Jaime L. Peters, Alex J. Sutton, David R. Jones, Keith R. Abrams, and Lesley Rushton. 2008. Contour-enhanced meta-analysis funnel plots help distinguish publication bias from other causes of asymmetry. *Journal of Clinical Epidemiology* 61, 10 (October 2008), 991–996. https://doi.org/10.1016/j.jclinepi.2007.11.010

[29] Diane Proudfoot. 2011. Anthropomorphism and AI: Turing’s much misunderstood imitation game. *Artificial Intelligence* 175, 5–6 (April 2011), 950–957. https://doi.org/10.1016/j.artint.2011.01.006

[30] Eileen Roesler, Dietrich Manzey, and Linda Onnasch. 2021. A meta-analysis on the effectiveness of anthropomorphism in human-robot interaction. *Science Robotics* 6, 58 (September 2021), eabj5425. https://doi.org/10.1126/scirobotics.abj5425

[31] Arleen Salles, Kathinka Evers, and Michele Farisco. 2020. Anthropomorphism in AI. *AJOB Neuroscience* 11, 2 (April 2020), 88–95. https://doi.org/10.1080/21507740.2020.1740350

[32] Fachri Eka Saputra, Dimitrios Buhalis, Marcjanna M. Augustyn, and Stefanos Marangos. 2024. Anthropomorphism-based artificial intelligence (AI) robots typology in hospitality and tourism. *Journal of Hospitality and Tourism Technology* 15, 5 (December 2024), 790–807. https://doi.org/10.1108/jhtt-03-2024-0171

[33] Tim Schreiter, Lucas Morillo-Mendez, Ravi T. Chadalavada, Andrey Rudenko, Erik Billing, Martin Magnusson, Kai O. Arras, and Achim J. Lilienthal. 2023. Advantages of multimodal versus verbal-only robot-to-human communication with an anthropomorphic robotic mock driver. In *2023 32nd IEEE International Conference on Robot and Human Interactive Communication (RO-MAN)*. IEEE, 293–300. https://doi.org/10.1109/ro-man57019.2023.10309629

[34] Martin Schwichow, Steve Croker, Corinne Zimmerman, Tim Höffler, and Hendrik Härtig. 2016. Teaching the control-of-variables strategy: A meta-analysis. *Developmental Review* 39 (March 2016), 37–63. https://doi.org/10.1016/j.dr.2015.12.001

[35] Uri Simonsohn, Leif D. Nelson, and Joseph P. Simmons. 2014. P-curve: A key to the file-drawer. *Journal of Experimental Psychology: General* 143, 2 (April 2014), 534–547. https://doi.org/10.1037/a0033242

[36] Nicolas Spatola and Thierry Chaminade. 2022. Cognitive load increases anthropomorphism of humanoid robot. The automatic path of anthropomorphism. *International Journal of Human-Computer Studies* 167 (November 2022), 102884. https://doi.org/10.1016/j.ijhcs.2022.102884

[37] Milena Tsvetkova, Taha Yasseri, Niccolo Pescetelli, and Tobias Werner. 2024. A new sociology of humans and machines. *Nature Human Behaviour* 8, 10 (October 2024), 1864–1876. https://doi.org/10.1038/s41562-024-02001-8

[38] Alexandra T. Tyra, Siobhán M. Griffin, Sarah-Beth Garner, Orla T. Muldoon, Ryan C. Brindle, Sarah E. Williams, Thomas A. Fergus, and Annie T. Ginty. 2026. Physiological responses to acute psychological stress as a biomarker for depression: A systematic review and meta-analysis. *Psychological Bulletin* 152, 5–6 (May 2026), 484–508. https://doi.org/10.1037/bul0000529

[39] Michelle Vaccaro, Abdullah Almaatouq, and Thomas Malone. 2024. When combinations of humans and AI are useful: A systematic review and meta-analysis. *Nature Human Behaviour* 8, 12 (October 2024), 2293–2303. https://doi.org/10.1038/s41562-024-02024-1

[40] Wim Van den Noortgate, José Antonio López-López, Fulgencio Marín-Martínez, and Julio Sánchez-Meca. 2013. Three-level meta-analysis of dependent effect sizes. *Behavior Research Methods* 45, 2 (June 2013), 576–594. https://doi.org/10.3758/s13428-012-0261-6

[41] Rens van de Schoot, Jonathan de Bruin, Raoul Schram, Parisa Zahedi, Jan de Boer, Felix Weijdema, Bianca Kramer, Martijn Huijts, Maarten Hoogerwerf, Gerbrich Ferdinands, Albert Harkema, Joukje Willemsen, Yongchao Ma, Qixiang Fang, Sybren Hindriks, Lars Tummers, and Daniel L. Oberski. 2021. An open source machine learning framework for efficient and transparent systematic reviews. *Nature Machine Intelligence* 3, 2 (February 2021), 125–133. https://doi.org/10.1038/s42256-020-00287-7

[42] Wolfgang Viechtbauer. 2005. Bias and efficiency of meta-analytic variance estimators in the random-effects model. *Journal of Educational and Behavioral Statistics* 30, 3 (September 2005), 261–293. https://doi.org/10.3102/10769986030003261

[43] Wolfgang Viechtbauer. 2010. Conducting meta-analyses in R with the metafor package. *Journal of Statistical Software* 36, 3 (2010), 1–48. https://doi.org/10.18637/jss.v036.i03

[44] Kai Chi Yam, Yochanan E. Bigman, Pok Man Tang, Remus Ilies, David De Cremer, Harold Soh, and Kurt Gray. 2021. Robots at work: People prefer—and forgive—service robots with perceived feelings. *Journal of Applied Psychology* 106, 10 (October 2021), 1557–1572. https://doi.org/10.1037/apl0000834

[45] Jakub Złotowski, Diane Proudfoot, Kumar Yogeeswaran, and Christoph Bartneck. 2015. Anthropomorphism: Opportunities and challenges in human–robot interaction. *International Journal of Social Robotics* 7, 3 (June 2015), 347–360. https://doi.org/10.1007/s12369-014-0267-6